\documentclass[12pt]{article}
\usepackage[margin=23mm]{geometry}
\usepackage{amsmath,amssymb,graphicx}
\usepackage[hidelinks]{hyperref}
\usepackage{epsfig}

\begin{document}

\title{Defining The Degree of Nonlocal Interaction via Its Tensor Representation}
\author{Zhi-Peng Wang, Jie Deng, Jun-Hui Wang, Hai-Jun Wang}
\date{}
\maketitle

\begin{abstract}
The metric tensor form of nonlocal interaction is proven to exist
for nonlocal terms in Schrodinger equation and Dirac field
equation respectively. We also give a qualitative definition of
the degree of nonlocal interaction via the understanding of this
tensor representation. We explain that while transferring from
integral form of nonlocal interaction to metric tensor form, the
degree of nonlocal interaction is preserved to be invariant.
\end{abstract}

\begin{center}
{\small Center for Theoretical Physics and School of Physics,\\Jilin
University, Changchun 130012, China}
\end{center}

\section{Introduction}

Nowadays, the phenomenon of nonlocal interactions has attracted
considerable interest across multiple
disciplines~\cite{1,2,3,4,5,6,7,8,9,10,11,11a,12,12a,12b,12c}. In physics
nonlocal interactions happen between extended particles, mostly
with an integrodifferential equation. In the fundamental domain
related to quantum fields, two distinct approaches have been
proposed to describe such interaction. One approach directly
introduces a minimal length scale into the theory~\cite{13,14},
while the other employs internal degrees of freedom that are
eventually integrated out~\cite{15a,15b,15c}. However, the latter
was subsequently shown to yield a local rather than a nonlocal
theory~\cite{16}. In parallel with the early developments of
nonlocal theory, quantum electrodynamics (QED) was established,
with quantum field theory (QFT) emerging shortly thereafter. QFT,
grounded in the point-particle paradigm, achieved remarkable
success through the technique of renormalization.

Although QFT provides a self-consistent framework based on point
particles, it unavoidably encounters ultraviolet (UV) divergences
in higher-order corrections. In the early stages, divergences were
handled by introducing a momentum cutoff,which effectively imposed
a finite particle minimal size. For example, even for the electron
which is generally regarded as a point-like particle, calculations
of self-energy and physical charge require such a cutoff. This
procedure later evolved into dimensional regularization, which
expresses the cutoff in terms of the experimental energy scale.
Consequently, the running cutoff imparts an effective,
energy-dependent size to the electron. In this way, QFT conceals
the apparent inconsistency between point-like assumptions and
physical behavior.

By contrast, nonlocal field theory (NFT) explicitly incorporates
particle size as a supplementary condition, while simultaneously
requiring unitarity and causality in analogy with QFT. Unlike the
rapid development of local quantum field theory, nonlocal quantum
field theory only began to take shape after 1970s~\cite{17,18,19}
and has been developing slowly ever since. A great deal of time
and effort has been devoted to making nonlocal theories satisfy
the basic principles or properties of quantum field theory
(Lorentz covariance, finiteness, unitarity, causality, and gauge
invariance). To achieve these properties, form factors are set as
infinite series of differential operators; however, this method
has not yet completely eliminated all ultraviolet divergences in
the S-matrix perturbation series for charged particles, and a
regularization procedure is still required~\cite{20,21}.
Furthermore, nonlocal fields within this framework, like local
fields, satisfy microscopic causality, which is an overly
restrictive requirement. Thus, the fundamental puzzle related to
particle size remains unresolved, especially while the
interactions become non-perturbative.

We have to treat the puzzle because the finite size of particles is not only
a fact but also a fundamental aspect of physical reality. This size is not
always the particles true physical dimension but can instead be shaped by
the surrounding fields for those point particles. For instance, the photon
fields surrounding electron or pion field around proton or neutron etc.

Traditionally, zero-dimensional points have been regarded as fundamental in
QFT because they support Lorentz covariance (and hence causality) as well as
conservation laws (and hence unitarity). Yet, through renormalization,
elementary particles acquire an effective size that varies with energy
scale, which directly incorporated in NFT. This leads us to the central
problem: how can the seemingly conflicting aspects of QFT and NFT be
reconciled? And one may ask further that is it possible to describe nonlocal
interactions within a point-like formalism? Such a formulation would retain
the advantages of point-based theories, i.e. the symmetry, causality, and
unitarity could be discussed under certain condition with no conflict. The
answer is yes. In this paper, we propose a method of representing nonlocal
integrals through local point-based constructions.

The constructions begins with general interactions between
spatially extended bodies. As for such interactions, whether
governed by classical gravity or microscopic forces, the finite
propagation speed of the interaction, constrained by the speed of
light, naturally gives rise to retardation effect among different
parts of each body. This effect becomes visible when one of the
bodies undergoes relative motion, such as orbital motion or
rotation. Obviously different parts of the body experience
nonuniform forces. In classical case, if the body is regarded as
sufficiently small in a given reference frame, this effect can be
adequately described by applying the stress tensor and strain
force of continuum mechanics to an infinitesimal cubic volume
element, thereby encoding the shear and elastic forces on each
surface of the cube~\cite{12,22,23,24,24a,24b}.

In microscopic case, however, such force differences cannot be
represented in the same manner as in the classical case. In
quantum physics, the observables occur in transitions among
states. So it is natural to rewrite the integral in which the
nonlocal potential becomes matrix elements between states in a
momentum or angular-momentum representation. In this way, one
formally arrives at a tensorial structure analogous to those used
in continuum mechanics where different "sides" of "complex cube"
are fabricated by the complex states. Each state is equal to a
point in space-time. In the present paper, we show that this
metric formulation arises naturally in a broad class of nonlocal
formalisms, and we provide several representative examples. We
also define the degree of nonlocal interactions, which is reserved
while transferring from integral form to metric form.

\section{Metric representation of nonlocal interactions}
In this section we attempt to write a spatially nonlocal potential
coupling field amplitudes to metric tensor form. We start from
actions~\cite{action} for Schr\"odinger eq. and Dirac eq., then
in a plane-wave basis, expand the fields to momentum modes. By
such step we obtain matrix elements of bilinear form on the space
of mode amplitudes. We first construct this form for a
Schr\"odinger field~\cite{SchroA,SchroB,SchroC,SchroD} and
then extend it to a Dirac field~\cite{DiracA,DiracB,DiracC},
for which each mode carries an additional spinor index. Finally we
use harmonic mapping to cancel the dependence on momenta, and
discuss dynamics in pure complex space, associated with equations
of our early work.

\subsection{Spatially nonlocal interactions in the Schr\"odinger equation.}
Let's start from classical action
\begin{equation}
S=\int L\,\mathrm{d} t.
\end{equation}
For a particle of mass $m$ in a local potential $V(\vec{x})$, the
classical Lagrangian is
\begin{equation}
L=\frac12 m\dot{x}^{2}-V(\vec{x}).
\end{equation}
Under variations of the trajectory with fixed endpoints this
Lagrangian gives Newton's equation of motion. In the field
description, the corresponding Lagrangian takes similar form by
transferring terms in eq.~(2) to expectation values, additionally
with a time derivative term of the field.
\begin{equation}
L=\int\left(-\psi^*\frac{\hbar^2}{2m}\nabla^2\psi
-\psi^*V(\vec{x})\psi+i\hbar\psi^*\frac{\partial\psi}{\partial t}
\right)\,\mathrm{d}\vec{x}.
\end{equation}
in which $\psi$ becomes the generalized coordinate, and
$\partial_i\psi$, $i=1,2,3$, are its derivatives. The time
derivative term is necessary for inquiring momenta conjugate to
$\psi$, by $p_\psi=\frac{\partial L}{\partial\dot{\psi}}$.
Further, $H=p_\psi\cdot\dot{\psi}-L$. The Schr\"odinger equation
can be derived by variation of this Lagrangian.

Now let's extend the interaction kernel to a nonlocal form,
\begin{equation}
L=\int\left(-\frac{\hbar^2}{2m}\psi^*\vec{\nabla}^2\psi
-\int\psi^*(\vec{x})V(\vec{x},\vec{x}')\psi(\vec{x}')\,\mathrm{d}\vec{x}'
+i\hbar\psi^*\frac{\partial\psi}{\partial
t}\right)\mathrm{d}\vec{x}.
\end{equation}
The corresponding action is
\renewcommand{\theequation}{5a}
\begin{equation}
S=\int L\,\mathrm{d}
t=\int\mathcal{L}\,\mathrm{d}\vec{x}\,\mathrm{d} t.
\end{equation}
and its decomposition into free and interaction terms can be
written as \addtocounter{equation}{-1}
\renewcommand{\theequation}{5b}
\begin{equation}
\begin{array}{rl}
\mathcal{L}&=-\frac{\hbar^2}{2m}\psi^*\vec{\nabla}^2\psi
-\int\psi^*(\vec{x})V(\vec{x},\vec{x}')\psi(\vec{x}')\,\mathrm{d}\vec{x}'
+i\hbar\psi^*\frac{\partial\psi}{\partial t}\\
&=\mathcal{L}_0+\mathcal{L}_I.
\end{array}
\end{equation}
\renewcommand{\theequation}{\arabic{equation}}

\noindent i.e.
\[
S=S_0+S_I.
\]
We are concerned about merely the interaction contribution
\begin{equation}
\begin{array}{rl}
S_I&=-\int\psi^*(\vec{x})V(\vec{x},\vec{x}')\psi(\vec{x}')\mathrm{d}\vec{x}\,\mathrm{d}\vec{x}'\,\mathrm{d} t\\
&=-\int\mathcal{H}(\vec{x},\vec{x}')\mathrm{d}\vec{x}\,\mathrm{d}\vec{x}'\,\mathrm{d}
t. \end{array}
\end{equation}
The nonlocal integrand $\mathcal{H}$ depends on both spatial
arguments. Concretely the interaction energy density is
\begin{equation}
\mathcal{H}_I(\vec{x})=-\mathcal{L}_I
=\int\psi^*(\vec{x})V(\vec{x},\vec{x}')\psi(\vec{x}')\,\mathrm{d}\vec{x}'.
\end{equation}
Here $\vec{x}'$ is a nonlocal variable on the right-hand side of
Eq.~(7).

Since we assume that the ideal $\mathcal{H}(\vec{x},\vec{x}')$ is
independent of time, the integration over $t$ in eq.~(6) becomes
trivial. Accordingly define the interaction quasi-action as minus
the interaction part of the action per unit time,
\begin{equation}
\widetilde
S_I=\int\psi^*(\vec{x})V(\vec{x},\vec{x}^{\prime})\psi(\vec{x}^{\prime})\mathrm{d}\vec{x}\,\mathrm{d}\vec{x}^{\prime}.
\end{equation}
The plane-wave expansions of the field $\psi(\vec{x}')$ and its
complex conjugate $\psi^*(\vec{x})$ are
\begin{equation}
\left\{\begin{array}{rl} \psi(\vec{x}')&=\int
C(\vec{k}')e^{i\vec{k}'\cdot\vec{x}'}\mathrm{d}\vec{k}',\\
\psi^*(\vec{x})&=\int
C^*(\vec{k})e^{-i\vec{k}\cdot\vec{x}}\mathrm{d}\vec{k}.
\end{array}\right.
\end{equation}

Here coefficients $C(\vec{k}')$, $C^*(\vec{k})$ are the
momentum-space amplitudes in this Fourier convention. Substituting
the expansions into Eq.~(8) yields
\begin{equation}
\widetilde S_I=\int
C^*(\vec{k})C(\vec{k}^{\prime})e^{-i\vec{k}\cdot\vec{x}}
V(\vec{x},\vec{x}^{\prime})e^{i\vec{k}^{\prime}\cdot\vec{x}^{\prime}}\mathrm{d}\vec{x}\,\mathrm{d}\vec{x}^{\prime}\,\mathrm{d}\vec{k}\,\mathrm{d}\vec{k}^{\prime}.
\end{equation}
The two spatial integrations define the momentum-space matrix
elements of the potential,
\begin{equation}
g_{\vec{k}\vec{k}^{\prime}}=\int
e^{-i\vec{k}\cdot\vec{x}}V(\vec{x},\vec{x}^{\prime})e^{i\vec{k}^{\prime}\cdot\vec{x}^{\prime}}\mathrm{d}\vec{x}\,\mathrm{d}\vec{x}^{\prime},
\end{equation}
so that the dependence on the states resides entirely in the
amplitudes,
\begin{equation}
\widetilde S_I=\int
C^*(\vec{k})C(\vec{k}^{\prime})g_{\vec{k}\vec{k}^{\prime}}\mathrm{d}\vec{k}\,\mathrm{d}\vec{k}^{\prime}.
\end{equation}
For periodic boundary conditions in a box of volume $V$, the
continuum limit of the mode sum is specified by
\begin{equation}\label{main13}
\sum_{\vec{k}}=\frac{V}{(2\pi)^3}\int\mathrm{d}\vec{k}.
\end{equation}
Here $V$ denotes the volume of the box. Absorbing the measure
factors into the discrete amplitudes gives
\begin{equation}
\widetilde
S_I=\sum_{\vec{k},\vec{k}^{\prime}}g_{\vec{k}\vec{k}^{\prime}}C_{\vec{k}}^*C_{\vec{k}^{\prime}}.
\end{equation}
Assume the summation is taken over finite wave-number bands
centered on $\vec{k}$ and $\vec{k}'$, further we replace local
amplitudes $C_{\vec{k}}$ with a new symbol
$\mathrm{d}\psi^{\vec{k}}$ with its apparent indication, and
summation is over repeated indices,
\begin{equation}
\widetilde S_I=g_{\vec{k}\vec{k}^{\prime}}\mathrm{d}\psi^{\vec{k}
*}\mathrm{d}\psi^{\vec{k}^{\prime}}.
\end{equation}
So far the kernel acts as a metric form on the retained complex
amplitudes.

\subsection{Spinor structure of the Dirac interaction.}
For a Dirac field, the procedure is totally analogous. In the
expansion, the coefficients $C_{\vec{k}}^*$ and $C_{\vec{k}'}$
become functions of momentum, and spinors $u_\alpha^*(\vec{p})$
and $u_\beta(\vec{p})$ are introduced. The corresponding action
is:
\[
S=\int\mathcal{L}\,\mathrm{d}\vec{x}\,\mathrm{d}t.
\]
The local kinetic and interaction terms are
\begin{equation}
\mathcal{L}=\bar\psi(i\mathord{\not\mathrel{\partial}}-m)\psi
+e\bar\psi\mathord{\not\mathrel{A}}\psi.
\end{equation}
The corresponding nonlocal form is
\begin{equation}
\begin{array}{rl}
\mathcal{L}&=\bar\psi(i\mathord{\not\mathrel{\partial}}-m)\psi(x)
+e\int\bar\psi(\vec{x},t)\mathord{\not\mathrel{A}}(\vec{x},t;\vec{x}',t')
\psi(\vec{x}',t')\,\mathrm{d}\vec{x}'\,\mathrm{d}t'\\
&=\bar\psi(x)(i\mathord{\not\mathrel{\partial}}-m)\psi(x)
+e\int\bar\psi(x)\mathord{\not\mathrel{A}}(x,x')\psi(x')\,\mathrm{d}^4x'\\
&=\mathcal{L}_0+\mathcal{L}_I.
\end{array}
\end{equation}

\noindent In contrast to the instantaneous Schr\"odinger kernel,
the Dirac kernel may couple fields at different times. The
decomposition
\[
S=S_0+S_I,
\]
therefore yields a double spacetime integral for the interaction,
\begin{equation}\label{main18}
S_I=e\int\bar\psi(x)\mathord{\not\mathrel{A}}(x,x')\psi(x^{\prime})\mathrm{d}^4x\,\mathrm{d}^4x^{\prime}.
\end{equation}
We restrict the mode expansion to positive-energy electron states
and use box normalization as above for Schr\"odinger equation.
\begin{equation}
\begin{array}{rl}
\psi(x')&=\sum_{\alpha,\vec{p}'}\left(\frac{mc^2}{VE_{\vec{p}'}}\right)^{1/2}
C_\alpha(\vec{p}')u_\alpha(\vec{p}')e^{-ip'x'/\hbar},\\
\bar\psi(x)&=\sum_{\beta,\vec{p}}\left(\frac{mc^2}{VE_{\vec{p}}}\right)^{1/2}
C_\beta^+(\vec{p})\bar u_\beta(\vec{p})e^{ipx/\hbar}. \end{array}
\end{equation}
Here $u_\alpha(\vec{p}')$ is a column spinor and $\bar
u_\beta(\vec{p})$ its adjoint counterpart~\cite{Mandl2010}.

We use the summed form directly instead of converting it into an
integral. Substitute Eq.~(19) into Eq.~(18), absorbing the
constants into $C_\alpha$ and $C_\beta^+$, so that
\[
C_\alpha(\vec{p}')\longrightarrow C_\alpha(p'),\qquad
C_\beta^+(\vec{p})\longrightarrow C_\beta^+(p).
\]
\begin{equation}
\begin{array}{rl}
S_I&=\displaystyle\sum_{\alpha,\beta}\sum_{\vec{p},\vec{p}'}
C_\beta^+(p)C_\alpha(p')\\
&\quad\displaystyle{}\times\int\bar u_\beta(\vec{p})e^{ipx/\hbar}
\mathord{\not\mathrel{A}}(x,x')e^{-ip'x'/\hbar}u_\alpha(\vec{p}')\,\mathrm{d}^4x\,\mathrm{d}^4x'.
\end{array}
\end{equation}
We define the double Fourier transform of the interactions by
\begin{equation}
\left\{\begin{array}{rl} \mathord{\not\mathrel{A}}(p,p')&=\int
e^{ipx/\hbar}\mathord{\not\mathrel{A}}(x,x')e^{-ip'x'/\hbar}\mathrm{d}^4x\,\mathrm{d}^4x',\\
A_{\sigma\rho}(p,p')&=\int
e^{ipx/\hbar}[\mathord{\not\mathrel{A}}(x,x')]_{\sigma\rho}
e^{-ip'x'/\hbar}\mathrm{d}^4x\,\mathrm{d}^4x'. \end{array}\right.
\end{equation}
Contracting the transformed kernel with the external spinors gives
the following equivalent matrix and component expressions
\begin{equation}
\begin{array}{rl}
\widetilde
S_I&=\displaystyle\sum_{\alpha,\beta}\sum_{\vec{p},\vec{p}'}
C_\beta^+(p)C_\alpha(p')
\bar u_\beta(\vec{p})\mathord{\not\mathrel{A}}(p,p')u_\alpha(\vec{p}')\\
&=\displaystyle\sum_{\alpha,\beta}\sum_{\sigma,\rho}\sum_{\vec{p},\vec{p}'}
C_\beta^+(p)C_\alpha(p') \bar
u_\beta^\sigma(\vec{p})A_{\sigma\rho}(p,p')u_\alpha^\rho(\vec{p}').
\end{array}
\end{equation}
The labels $\alpha,\beta$ enumerate spin states, whereas
$\sigma,\rho$ index the components of the spinors. Again we define
interaction quasi-action as
\begin{equation}\label{main23}
\widetilde
S_I=\sum_{\alpha,\beta}\sum_{\sigma,\rho}\sum_{\vec{p},\vec{p}^{\prime}}
C_\beta^+(p)C_\alpha(p')\bar u_\beta^\sigma(\vec{p})
A_{\sigma\rho}(p,p^{\prime})u_\alpha^\rho(\vec{p}^{\prime}).
\end{equation}
As in the Schr\"odinger case, we restrict the momenta to finite
neighborhoods. In the rest basis, the adjoint and direct field
variations are defined by
\[
\mathrm{d}\bar\psi^\sigma(p)=\sum_\beta C_\beta^+(p)\bar
u_\beta^\sigma(\vec{p}),
\]

\noindent and
\begin{equation}
\mathrm{d}\psi^\rho(p')=\sum_\alpha
C_\alpha(p)u_\alpha^\rho(\vec{p}').
\end{equation}
Substitution eq.~(24) into Eq.~(23) yields
\begin{equation}\label{main25}
\begin{array}{rl}
\widetilde S_I&=A_{\sigma\rho}(p,p')\,
\mathrm{d}\bar\psi^\sigma(p)\,\mathrm{d}\psi^\rho(p')\\
&=g_{\sigma\rho,pp'}\,
\mathrm{d}\bar\psi^{\sigma,p}\,\mathrm{d}\psi^{\rho,p'}.
\end{array}
\end{equation}
In the second line, each spinor component and its momentum label
form a single index. The metric $g$ is thus the kernel $A$
expressed in these combined indices. The repeated momentum labels
again indicate sums over the retained modes.

\subsection{Relation to the harmonic-map action.}
The preceding construction assigns a quadratic form to field
variations. To eliminate the momentum-dependence in above action,
we first recover the integral over $\vec{p}$ in eq.~(\ref{main25})
by eq.~(\ref{main13}), again absorbing the coefficients,
\begin{equation}\label{main26}
\begin{array}{rl}
\widetilde S_I&=\displaystyle\int g_{\sigma\rho}(p,p')\,
\mathrm{d}\bar\psi^\sigma(p)\,\mathrm{d}\psi^\rho(p')\,
\mathrm{d}\vec{p}\,\mathrm{d}\vec{p}'\\
&=\displaystyle\int\widetilde g_{\sigma\rho}(p,p')\,
\mathrm{d}\bar\psi^\sigma(p)\,\mathrm{d}\psi^\rho(p')\,
\mathrm{d}p\,\mathrm{d}p'.
\end{array}
\end{equation}
By treating its coefficients, we can write eq.~(\ref{main26}) to
the covariant form, since its original form eq.~(\ref{main18}) is
Lorentz invariant.

Now let's consider two Riemannian manifolds $M$ and $N$. Let
$p^\mu$, $\mu=1,2,3$, be local coordinates on $M$, and let
$\psi^\alpha$, $\alpha=1,2,3,4$, be local coordinates on $N$.

Their line elements are
\begin{equation}
\mathrm{d}s^2=g_{\mu\nu}(p)\,\mathrm{d}p^\mu\,\mathrm{d}p^\nu,
\qquad \dim(M)=4,
\end{equation}
\begin{equation}
\mathrm{d}S^2=G_{\alpha\beta}(\psi)\,\mathrm{d}\psi^\alpha\,
\mathrm{d}\psi^\beta,\qquad \dim(N)=4.
\end{equation}
A field configuration defines a map
\begin{equation}
\begin{array}{rcl}
\psi:\ M&\longrightarrow&N,\\
p&\longmapsto&\psi(p).
\end{array}
\end{equation}
The mapping is named harmonic if it is governed by the
Euler--Lagrangian eq. from the action
\begin{equation}\label{main30}
A=\int\mathrm{d}^4x\,\sqrt{g}\,
\left[-\frac{1}{2}g^{\mu\nu}\partial_\mu\psi^\alpha
\,\partial_\nu\psi^\beta\,G_{\alpha\beta}(\psi)\right].
\end{equation}
Here $\partial_\mu=\partial/\partial p^\mu$, and $g$ denotes the
determinant of the domain metric.

To apply harmonic mapping, we reorganize the steps leading from
Eq.~(\ref{main23}) to Eq.~(\ref{main26}).

Any spinor with momentum $\vec{p}$ can be obtained from a spinor
at rest by a Lorentz transformation. For an electron at rest,
there are only two spin states, represented by
\begin{equation}
u_{\alpha}(0) = \left(\begin{array}{c}
1 \\
0 \\
0 \\
0
\end{array}\right)\quad \mbox{or}\quad\left(\begin{array}{c}
0 \\
1 \\
0 \\
0
\end{array}\right),\quad\quad\alpha = 1,2.
\end{equation}
Denoting this transformation by $\Lambda$, we have
\begin{equation}
\Lambda = \exp\left( - \frac{1}{2}\omega_{\mu\nu}S^{\mu\nu}
\right),
\end{equation}
where
\begin{equation}
S^{\mu\nu} = \frac{i}{4}\left\lbrack \gamma^{\mu},\gamma^{\nu}
\right\rbrack.
\end{equation}
For a boost along the $x$ axis, the above expression for $\Lambda$
reduces to
\begin{equation}
\Lambda = \exp\left( - \frac{u}{2}\gamma_{x}\gamma_{t} \right),
\end{equation}
where
\begin{equation}
\mathrm{ch}\, u = \frac{1}{\sqrt{1 - v^{2}}},\qquad \mathrm{sh}\,
u = \frac{v}{\sqrt{1 - v^{2}}}.
\end{equation}
Thus, for momentum $p$ along the $x$ axis, the spinor
$u_{\alpha}\left( \vec{p} \right)$ is given by
\begin{equation}
u_{\alpha}(p) = \sqrt{\frac{E + m}{2m}}\left(
\mathord{\not\mathrel{p}} + m \right)u_{\alpha}(0).
\end{equation}
It follows that
\begin{equation}\label{spinordiff}
d\, u_{\alpha}(p) = \sqrt{\frac{E +
m}{2m}}\,\gamma^{\mu}u_{\alpha}(0)\, dp_{\mu}.
\end{equation}

Starting from Eq.~(\ref{main23}), we define $d{\widetilde{S}}_{I}$
by absorbing the corresponding coefficients into
$g_{\sigma\rho}(p,p')$. We also absorb $C_{\beta}^{+}(p)$ and
$C_{\alpha}(p')$ into $g_{\sigma\beta}$. With summation over
repeated indices, we write
\begin{equation}
d{\widetilde{S}}_{I} = g_{\sigma\rho}^{\alpha\beta}(p,p')\,
d{\bar{u}}_{\beta}^{\sigma}\left( \vec{p} \right)\,
du_{\alpha}^{\rho}\left( \vec{p}' \right).
\end{equation}
Note that all three differentials denoted by $d$ are newly defined
here at the same time. This definition corresponds to the
transition from a global description of a flat $\psi$ to a
description of a curved $\psi$. For the local description, we use
$d\psi$.

Using Eq.~(\ref{spinordiff}) and again absorbing factors such as
$\sqrt{\frac{E + m}{2m}}\,\gamma^{\mu}u_{\alpha}(0)$ into
$g_{\sigma\rho}$, we finally obtain
\begin{equation}\label{momentum}
d{\widetilde{S}}_{I}(p,p') = {\widetilde{g}}^{\mu\nu}(p,p')\,
dp_{\mu}\, dp'_{\nu}.
\end{equation}
The indices $\mu$ and $\nu$ arise from $\gamma^{\mu}$,
$\gamma^{\nu}$ and their transposes. Substituting
Eq.~(\ref{momentum}) into Eq.~(\ref{main26}), we have
\begin{equation}
{\widetilde{S}}_{I} = \int d{\widetilde{S}}_{I}(p,p')\, dp\, dp'.
\end{equation}

We now apply a double harmonic mapping to Eq.~(\ref{momentum}),
\begin{equation}
p\mapsto\bar{\psi},\qquad p'\mapsto\psi.
\end{equation}
We thus obtain
\begin{equation}
d\widetilde{S}\left( \bar{\psi},\psi \right) =
{\widetilde{g}}_{\alpha\beta}\left( \bar{\psi},\psi \right)\,
d{\bar{\psi}}^{\alpha}d\psi^{\beta}.
\end{equation}

If we now set $d = \gamma^{\mu}\partial_{\mu}$ and use the
relation
\begin{equation}\label{clifford}
2g^{\mu\nu} = \gamma^{\mu}\gamma^{\nu} + \gamma^{\nu}\gamma^{\mu},
\end{equation}
we obtain the following form:
\begin{equation}
d{\bar{\psi}}^{\alpha}d\psi^{\beta} \longrightarrow
g^{\mu\nu}\partial_{\mu}{\bar{\psi}}^{\alpha}\partial_{\nu}\psi^{\beta}.
\end{equation}
Under the harmonic mapping, we let
\begin{equation}
{\widetilde{g}}^{\mu\nu}(p,p') \longrightarrow
G_{\alpha\beta}\left( \bar{\psi},\psi \right).
\end{equation}
Equation~(\ref{main26}) then takes the form
\begin{equation}
{\widetilde{S}}_{I} = \int d^{4}p\, d^{4}p'\left\lbrack -
\frac{1}{2}g^{\mu\nu}\partial_{\mu}{\bar{\psi}}^{\alpha}\partial_{\nu}\psi^{\beta}G_{\alpha\beta}\left(
\bar{\psi},\psi \right) \right\rbrack,
\end{equation}
where we have set $g = 1$. Here we have generalized the usual
harmonic mapping to a double harmonic mapping. Through these
steps, we obtain the metric tensor form corresponding to the
interaction action in our earlier paper \cite{25},
\begin{equation}
A\left( \bar{\psi},\psi \right) = G_{\alpha\beta}\left(
\bar{\psi},\psi \right)\, d{\bar{\psi}}^{\alpha}d\psi^{\beta}.
\end{equation}
Here we have again used Eq.~(\ref{clifford}) to return to the
formulation in complex space~\cite{25}. Conversely, inverse
harmonic mapping together with
\begin{equation}
2g^{\mu\nu}=\gamma^\mu\gamma^\nu+\gamma^\nu\gamma^\mu,
\end{equation}
provides a route back to quadratic form of Dirac equation with
nonlocal effects, as discussed in comments. 

\section{The Degree of Nonlocality}

\label{sec:dnl-degree}

In what follows, we will extract the concept of the degree of nonlocality
from the integral form of the nonlocal interaction and further show that the
equivalent tensor formulation implicitly incorporates this degree of
nonlocality into its metric. The extraction relies mainly on physical
reasoning rather than strictly on a logical derivation from a given
expression. It is a qualitative discussion.
\begin{equation}  \label{eq:dnl-kernel}
\int_{\Omega}V(x,x^{\prime})\psi(x^{\prime})\,\mathrm{d} x^{\prime}.
\end{equation}

First, as shown in Fig.~\ref{fig:dnl1}, consider any two points $x^{\prime}$
and $x^{\prime\prime}$ in the region $\Omega$ of integration. Their
interactions with $x$ can be viewed as equivalent if we disregard the
difference in their distances from $x$. In that case, the integral reduces
to a two-point interaction between $x$ and the geometric center of the
region $\Omega$ and thus takes the form of a local interaction. Here,
equivalence means that the interaction potentials have exactly the same
form. For example, the potentials between $x^{\prime}$ and $x$ and between $%
x^{\prime\prime}$ and $x$ may both have the form $1/r$, $r=|\vec{x}-\vec{x}%
^{\,\prime}|$, although in most cases we cannot write down the potentials
analytically. This situation corresponds to a conservative force.

\medskip\noindent
\begin{minipage}{\linewidth}
\centering
\refstepcounter{figure}\label{fig:dnl1}
\includegraphics[width=.43\linewidth]{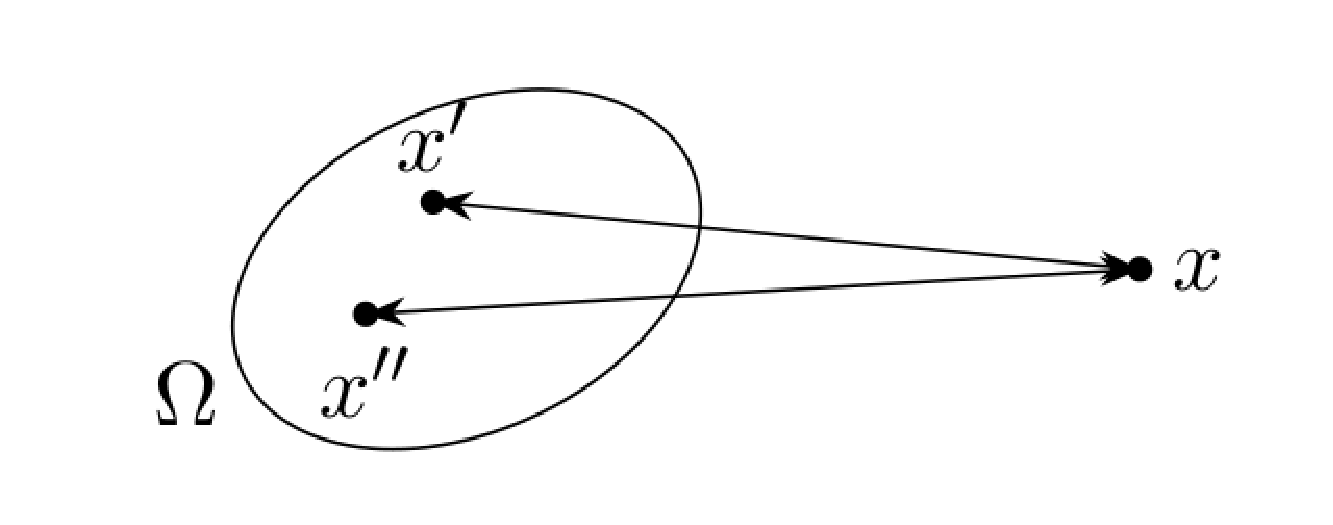}\par
\smallskip
{\small\textbf{Figure~\thefigure{}.} Points $x'$ and $x''$ in the source region $\Omega$ interact with the observation
point $x$.\par}
\end{minipage}

\medskip

The picture of nonlocal interaction in Fig.~\ref{fig:dnl1} can apply mainly
to cases involving the nucleus of molecules. For elementary particles
appearing in the process, we turn to quantum field theory to further analyse
the picture. Consider an electron, for example. Layers of screening charge
emerge around the rapidly moving electron. As a result of screening, its
effective charge approaches zero in the limit of infinite distance. Figure~%
\ref{fig:dnl2}a gives a schematic representation of the result of
a renormalization group calculation~\cite{Su99}. A test charge at
a distant point B would experience this screening effect. As it
approaches the charge centre of region A, it would experience an
increasingly strong interaction. With this screening process, the
polarization of the photons that mediate the interaction between A
and B will change its effective strength in another way
(Fig.~\ref{fig:dnl2}b). If we take both effects into account for
each charge in $\Omega$, we can distinguish the potential between
$x^{\prime}$ and $x$ from that between $x^{\prime\prime}$ and $x$,
since both effects depend on momentum and may therefore depend on
distance in position space.
\begin{equation}  \label{eq:dnl-momentum}
V(x,x^{\prime},k_{x^{\prime}}).
\end{equation}
This picture applies when $x$ and $\Omega$ collide at high relative
momentum. Consider, for example, a head-on collision between an electron and
an atomic nucleus in an oxygen molecule.

\medskip\noindent
\begin{minipage}{\linewidth}
\centering
\refstepcounter{figure}\label{fig:dnl2}
\includegraphics[width=.52\linewidth]{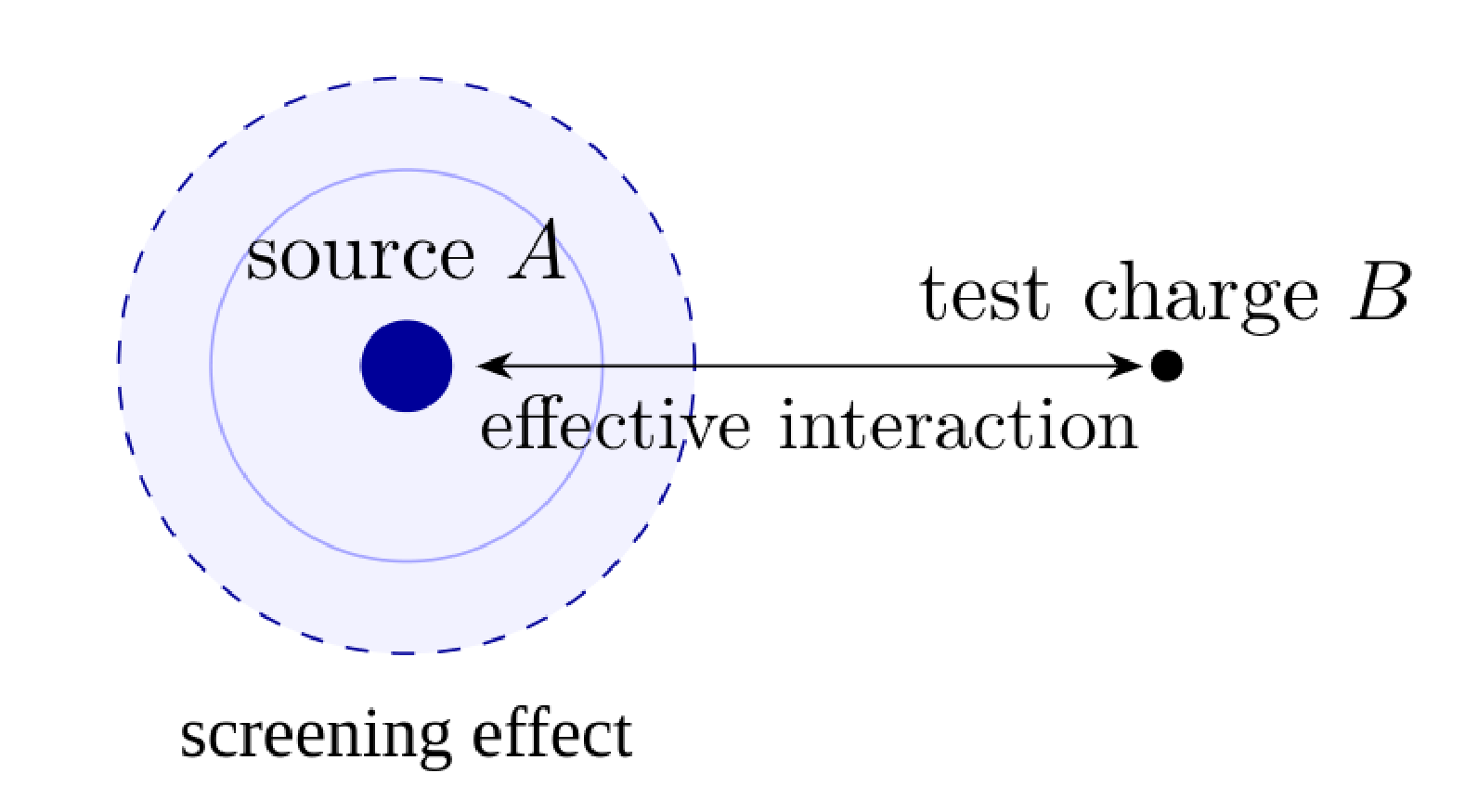}\par
\smallskip
{\small\textbf{Figure~\thefigure{}a.} Charge screening around source A and the effective interaction with test charge B.\par}
\end{minipage}

\medskip

\medskip\noindent
\begin{minipage}{\linewidth}
\centering

\includegraphics[width=.53\linewidth]{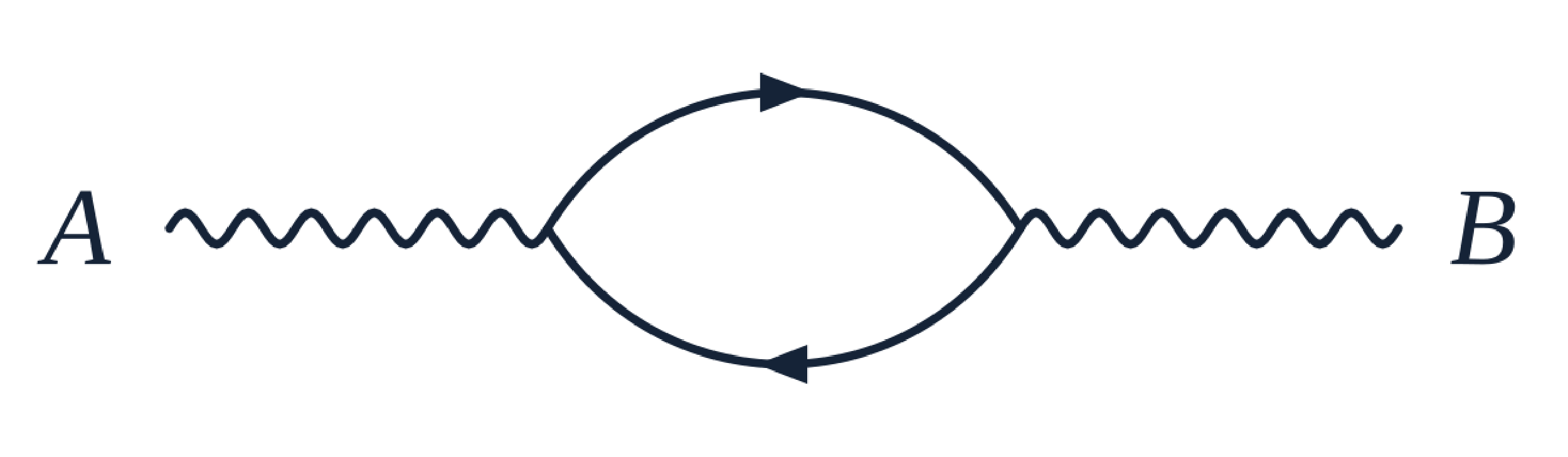}\par
\smallskip
{\small\textbf{Figure~\thefigure{}b.} Photon polarization in the interaction between A and B.\par}
\end{minipage}

\medskip

Our search for a degree of nonlocality focuses on how the interaction
between $x^{\prime}$ and $x$ differs from that between $x^{\prime\prime}$
and $x$. In both Fig.~\ref{fig:dnl1} and Fig.~\ref{fig:dnl2}, the size of
the region $\Omega$ is exaggerated. In a classical case, we view this small
volume as a small cube and assume that the interaction varies from face to
face, allowing us to distinguish $x^{\prime}$ from $x^{\prime\prime}$. In a
quantum case, we can proceed similarly, but in configuration space rather
than in a space-time volume. In the quantum description, we use states in
place of space-time points because all quantum observable effects arise in
transitions between states. For example, in the renormalization group
method, a cutoff at large momentum $p$ removes most states of the
configuration space, reducing our original infinite-dimensional complex
Hilbert space of states to a very small complex region. In short, we can
choose an arbitrarily small (parameter) configuration space to reduce the
complexity. In the quantum case, if the integral representation has already
been reduced to such a small (space-time) volume, then, as in our earlier
derivation, we can describe it in corresponding complex tensor form via the
harmonic mapping. In the following two examples, by comparing the real and
complex tensor descriptions, we not only confirm that such a tensor
description can express the difference between $x^{\prime}$ (state 1) and $%
x^{\prime\prime}$ (state 2), but also find a common feature among
interactions: feedback!

I. In a classical continuous system with nonlocal
interactions~\cite{22}, feedback occurs naturally, as in debris flows and
turbulence. We will infer below that it is just this "feedback"
across scales, from macroscopic to microscopic, that leads to a
self-similar structure. Continuing with the picture described in
above, we decompose three-dimensional space into small cells
(cubes). Pressure and shear stress are naturally present on each
face of a cube. These forces can be naturally described by a
tensor, and they also satisfy a corresponding integro-differential
equation~\cite{23}. Figure~\ref{fig:dnl3} illustrates this
feedback. Suppose that mud cell 3 mediates the interaction between
cells 1 and 2. Cell 3 itself experiences similar interactions in
its inner layers, but on a different scale. This feedback in the
interaction becomes clearer as our analysis proceeds from the
macroscopic to the microscopic scale, and this feedback causes the
interaction to become nonlinear. This feedback is analogous to the
photon polarization discussed above.

\medskip\noindent
\begin{minipage}{\linewidth}
\centering
\refstepcounter{figure}\label{fig:dnl3}
\includegraphics[width=.84\linewidth]{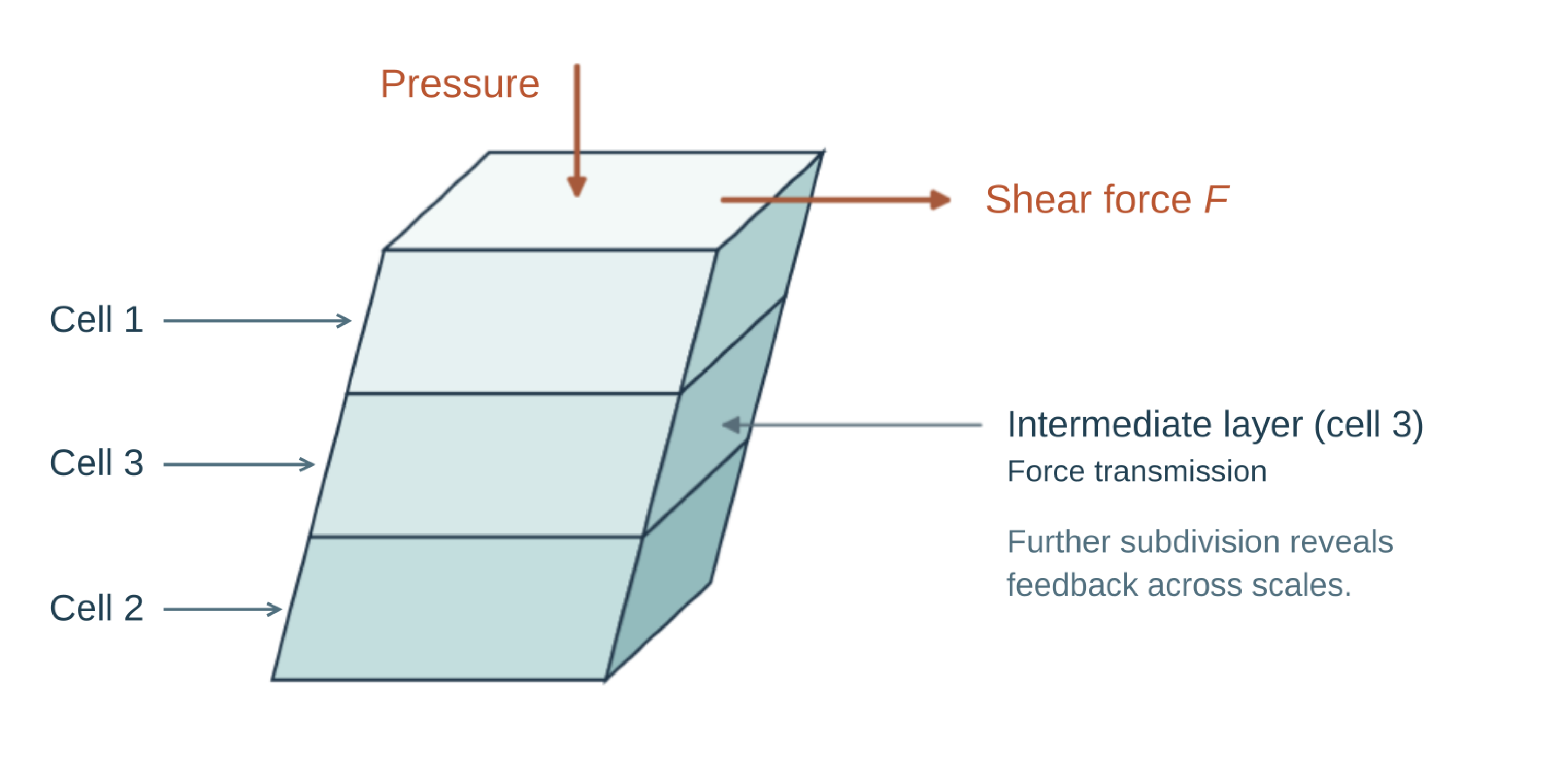}\par
\smallskip
{\small\textbf{Figure~\thefigure{}.} Applied pressure and shear force $F$ on a layered block. The intermediate layer (cell
3) transmits forces between cells 1 and 2. Subdividing the layers illustrates
feedback across scales.\par}
\end{minipage}

\medskip

To illustrate one aspect of this feedback, let's consider
compression. For example, suppose that the compression ratio is
$3/4$ for all the mud cubes, from large to small scales. A
two-dimensional construction gives an equation that expresses this
similarity and yields a scale dimension different from 2. This
dimension is essential to a deeper understanding of these
interactions. Figure~\ref{fig:dnl4} shows the construction and the
corresponding scaling relation for a compression ratio of $3/4$.

\medskip\noindent
\begin{minipage}{\linewidth}
\centering
\refstepcounter{figure}\label{fig:dnl4}
\includegraphics[width=.74\linewidth]{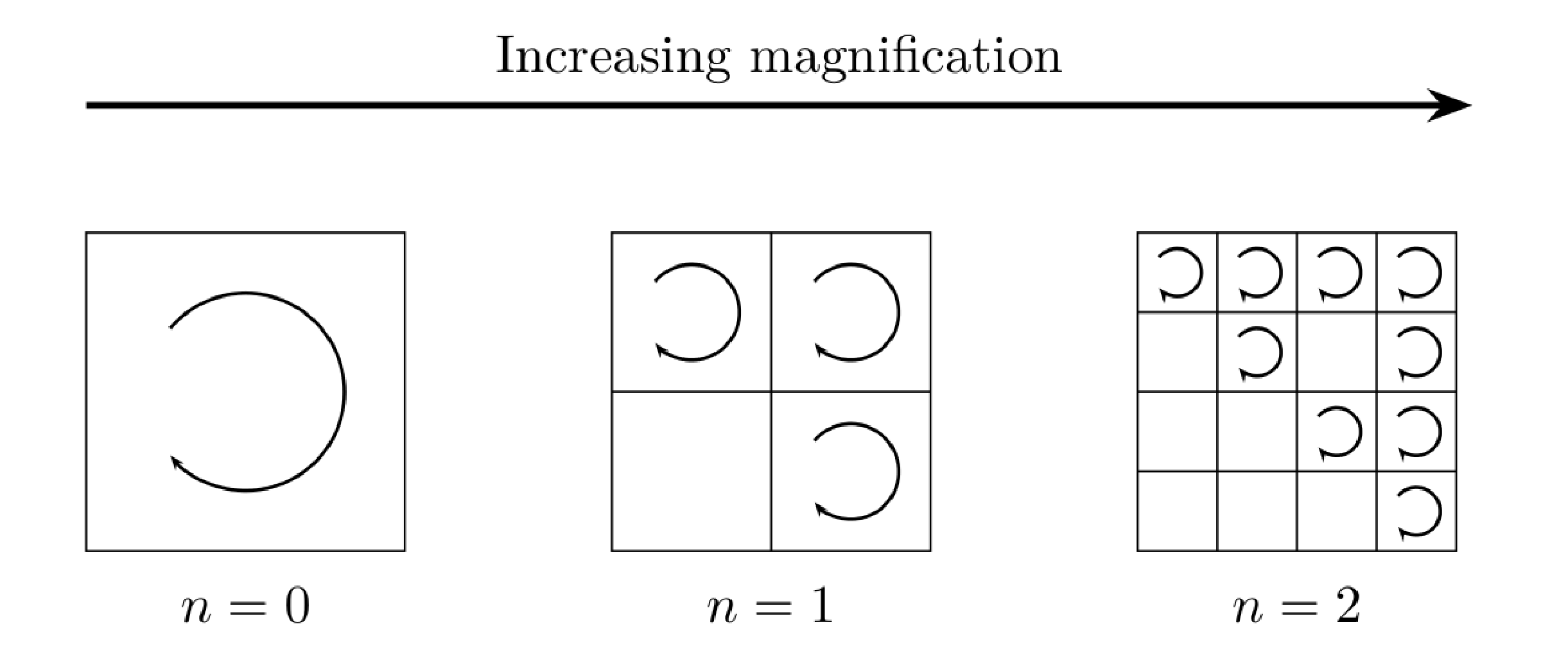}\par
\smallskip
{\small\textbf{Figure~\thefigure{}.} At each step, three of the four subsquares are retained. After $n$ steps the relative
length scale is $r=(1/2)^n$ and the retained fraction is $S(r)=(3/4)^n$. Thus the
scaling exponent is $\mu=2-\ln 3/\ln 2$, and $\mathrm{d}S/\mathrm{d}\ln r=\mu S$.\par}
\end{minipage}

\medskip

\begin{equation}  \label{eq:dnl-Ssimple}
S(r)=r^{\mu},
\end{equation}
\begin{equation}  \label{eq:dnl-iteration}
\left(\frac34\right)^n=\left[\left(\frac12\right)^n\right]^{\mu},
\end{equation}
\begin{equation}  \label{eq:dnl-mu}
\mu=2-\frac{\ln 3}{\ln 2},
\end{equation}
\begin{equation}  \label{eq:dnl-Sgeneral}
S(r)=S_0r^{d-D}=S_0r^{\mu},
\end{equation}
\begin{equation}  \label{eq:dnl-flow}
\frac{\mathrm{d} S(r)}{\mathrm{d}\ln r}=(d-D)S(r)=\mu S(r).
\end{equation}

II. Let us now return to the main topic, the treatment of the integral $%
\int_{\Omega}V(x,x^{\prime})\psi(x^{\prime})\,\mathrm{d} x^{\prime}$. In the
interaction picture, we write the master equation as
\begin{equation}  \label{eq:dnl-evolution}
\frac{\mathrm{d}}{\mathrm{d} t}|\psi(x)\rangle =\int
V(x,x^{\prime})\psi(x^{\prime})\,\mathrm{d} x^{\prime}+|\psi(0)\rangle.
\end{equation}
Using a derivation analogous to that for the scattering $S$-matrix, we
obtain
\begin{equation}  \label{eq:dnl-state}
|\psi(x,t)\rangle=S|\psi(0)\rangle,
\end{equation}
while
\begin{equation}  \label{eq:dnl-Sseries}
S=\sum_{n=1}^{\infty}\int\!\int\!\int\cdots\int
V(x,x^{\prime})V(x^{\prime},x^{\prime\prime})\cdots\,\mathrm{d} x^{\prime}%
\mathrm{d} x^{\prime\prime}\cdots.
\end{equation}
The operator $S$ used here differs from the conventional $S$-matrix in that
it has no zeroth-order term ($n=0$). The calculation includes loop-diagram
corrections similar to those in renormalization group calculations.

In our experience, the results of these calculations implicitly
contain a similarity structure like that of the loop diagrams in
standard QFT. Moreover, it is well known that the final equation
has a form similar to that of the equation obtained from
Fig.~\ref{fig:dnl4}~\cite{Su99}. We use the conventional term
"renormalization group equation" for this equation, which contains
an anomalous dimension in it.

One aspect of this feedback (the similarity structure) is that it
modifies the coupling constant of the interaction. As in the
discussion of photon polarization above, it is the perturbative
nature of QED that allows us to express corrections to the
interaction as varying coefficients. This "similarity feedback" is
a common feature of two examples above.

On physical grounds, we now believe that the feedback mechanism is
a universal phenomenon for the three microscopic fundamental
forces. Consider, for example, the interaction between quarks. The
gluons that mediate the interaction repeatedly split into
quark--antiquark pairs, modifying their own interaction. In
addition, the gluon itself carries color, so it naturally exhibits
self-interaction, giving rise to extra feedback. The situation
becomes more complicated than in QED, but calculations are
possible at high energies because asymptotic freedom allows a
perturbative treatment. Enlightened by the analogy with the mud
compression [Fig.~\ref {fig:dnl4}], we infer that the space in
which gluons mediate the strong interaction can no longer be of
four dimensions. In this picture, the gluons appear to be
"compressed" or "stretched" by a scaling factor at different
scales.

We can now summarize what we mean by the degree of nonlocality.
First, we should focus on the potentials that mediate
interactions. Because of various "feedback" mechanisms, these
potentials form a local similarity structure. How does this
feedback relate to the difference between the $x^{\prime}x$ and
$x^{\prime\prime}x$ interactions? Although the feedback and
similarity we have described above represent only one aspect and
thus give an incomplete picture, we can use these features to
establish the concept of the degree of nonlocality: the deviation
from the spatial (or space-time) dimension caused by a nonlocal
interaction (this deviation is also related to the self-similarity
dimension, or scaling dimension). This deviation in dimension
would definitely lead to nonconservation of the local
energy-momentum tensor current for the boson fields that mediate
interactions, since the conservation needs scaling invariance,
which is a strong constraint for a non-free boson field.

We have seen that, because we chose the initial plane wave $|\psi(0)\rangle$%
, the degree of nonlocality in $\int_{\Omega}V(x,x^{\prime})\psi(x^{\prime})%
\,\mathrm{d} x^{\prime}$ is hidden in an $S$-matrix-like
order-by-order expansion of the interaction. Such an expression
naturally contains a similarity structure. When we decompose the
integration space into small cubes, the degree of nonlocality
arising from such a similarity structure does not disappear. The
derivation of the tensor formulae shows how this degree of
nonlocality enters the metric $g_{\mu\nu}$ and acts like the
"gluons" in the mud blocks. In the quantum case, space-time points
are replaced by states, each represented by a point in complex
space. States form the "cubes" in complex space because, in QFT,
interactions occur among states. Analogously, the similarity is
encoded in the complex coefficients $g_{\alpha\beta}$. Physical
constraints limit the extent to which this similarity structure
holds. This is reflected in the different boundary conditions
imposed on $g_{\mu\nu}$ ($g_{\alpha\beta}$) in different
situations. Whatever the restrictions, feedback is still present
over certain ranges of scales.

Now we can understand nonlocality from a new perspective.
Nonlocality seems to reflect the correlation between different
scales, which manifests itself in similarity and feedback. This
observation relates the degree of nonlocality to the difference
between the paths $xx^{\prime}$ and $ xx^{\prime\prime}$. While
$\Omega$ and $x$ have relative motion and rotation, the two paths
differ, so the feedback along one path differs from that along the
other. The corresponding interactions therefore differ as well.
Despite differences in the details of the calculations, classical
and quantum nonlocality share this picture of local path-dependent
(state-dependent) feedback.

\section{Conclusion and Discussion}

We began by asking how a pointwise description can retain the
spatial extent of an interaction. In the Schr{\"o}dinger case, the
answer can be seen directly by comparing Eqs. (8) and (12). A
Fourier transform in both spatial arguments of the potential gives
its matrix elements between pairs of plane waves. With a complete
plane-wave expansion, the value of the interaction quasi-action is
unchanged. The spatial range of the potential is then encoded in
the dependence of these matrix elements on both wave vectors.

For the Dirac field, the kernel can also connect different times.
In the positive-energy sector considered here, each mode carries a
momentum label and a spinor index. Combining these labels gives
the interaction the metric form of Eq. (25). We then associate the
two momentum arguments separately with the adjoint field and the
field itself. This double harmonic mapping leads to the quadratic
form in Eq. (47), in which the interaction enters through
$G_{\alpha\beta}\left( \bar{\psi},\psi \right)$. The resulting
description is local in the space of field variables. The original
coupling between distinct space-time points remains essential to
its construction.

Our discussion of the degree of nonlocality starts from a related
question. How differently do two parts of an extended source
interact with the same observation point? In a continuum, the
answer depends on how forces are transmitted through the medium.
In the quantum problem, successive interactions sample different
intermediate states. In both cases we ask how feedback changes the
fraction of the interaction retained as the scale of observation
is varied. For the self-similar construction in Fig. 4, this
dependence is measured by the exponent $\mu=d-D$ in Eqs. (54) and
(55), where D is the similarity dimension and d is the embedding
dimension.

Next step we may use the Perey-Buck potential~\cite{SchroC} to give a first
test of what the metric representation retains. Its Gaussian range
can be read from the dependence of the kernel on the separation of
the two positions or, at fixed momentum transfer, from the
dependence of its Fourier transform on the mean wave vector. The
numerical methods of Ref.~\cite{SchroD} would allow us to examine how
accurately this range is recovered as the number of retained modes
increases. Recovering a length and recovering a scaling exponent
are distinct tests. For a kernel exhibiting self-similarity, one
could compare the logarithmic slopes of the retained fraction
before and after the double harmonic mapping. Agreement over a
common scaling interval would provide quantitative evidence for
the proposed invariance.

\end{document}